\documentclass[10pt,a4paper]{article}
\usepackage[T1]{fontenc}
\usepackage[utf8]{inputenc}
\usepackage{lmodern,xcolor}
\definecolor{docnotelinkcolor}{rgb}{0,0,0}
\usepackage[margin=20mm]{geometry}
\usepackage{amsmath,amssymb,graphicx,booktabs,textcomp}
\usepackage{authblk}
\usepackage[section]{placeins}
\usepackage[numbers,sort&compress]{natbib}
\usepackage[font=small,labelfont=bf]{caption}
\usepackage[hidelinks]{hyperref}
\DeclareUnicodeCharacter{00B1}{\ensuremath{\pm}}
\providecommand{\Dng}{\Delta n_\mathrm{g}}
\providecommand{\Ib}{\mathrm{IB}}
\providecommand{\El}{\mathrm{EL}}
\title{Broadband Mid-Infrared Silicon 3-dB Directional Coupler with FAQUAD Mode Evolution and Compact Euler Access Bends}
\author[1]{A. Al Ateqi}
\author[1]{H. Zafar}
\author[2,3,*]{M. F. Pereira}
\affil[1]{Department of Physics, Khalifa University of Science and Technology, 127788 Abu Dhabi, United Arab Emirates}
\affil[2]{MP Quantum Photonics, PO Box 4848,Ajman, United Arab Emirates}
\affil[3]{Institute of Physics, Czech Academy of Sciences, 18221 Prague, Czech Republic}
\affil[*]{Correspondence: \href{mailto:pereira@fzu.cz}{pereira@fzu.cz}}
\date{}
\begin{document}
\maketitle
\begin{abstract}
Compact broadband mid-infrared splitters require control of the coupling section and its access structures. We propose a silicon 3-dB directional coupler for the 3.0--3.5~$\mu$m window on a 500~nm silicon-on-insulator platform, combining fast quasi-adiabatic (FAQUAD) mode evolution with Euler access S-bends of 10~$\mu$m minimum radius. Local modal and coupled-mode calculations determine the taper profile, while three-dimensional finite-difference time-domain simulations evaluate the assembled device. The single-etch layout has a 52.1~$\mu$m taper and a total length of 117.8~$\mu$m. For either input arm, simulations predict excess loss below 0.16~dB and power imbalance within $\pm1.3$~dB across the 500~nm window. Separately applied systematic deviations of $\pm10$ and $\pm20$~nm in common arm width, silicon thickness or coupling gap give a maximum imbalance magnitude of 1.81~dB and excess loss below 0.17~dB. A group-index-matched rib implementation, evaluated with its isolated-section coupling length retained, illustrates how uncompensated access coupling can modify a locally flattened splitting response. These results identify a compact candidate for broadband mid-infrared power splitting and emphasize evaluating coupling and access structures together.
\end{abstract}

\section{Introduction}

Integrated mid-infrared (MIR) photonics offers a route to compact spectroscopic systems for environmental monitoring, industrial process control and biomedical analysis.
Alongside advances in sources and sensing platforms,\cite{Tredicucci2024-lb, Scalari2019-me,Corbett2025-qt,mitchell2024,lin2018,lpor.202502253}
MIR circuit development requires passive components that control polarization, guide light through compact bends and manage coupling between neighbouring waveguides. \cite{photonics13121155,Zafar2025-rw,Zafar2025-zb,Zafar2024-cz} The MIR contains fundamental molecular vibrational bands that provide strong absorption features for chemical identification. \cite{woodward2019,gordon2022}
Recent reviews summarize advances in MIR sources, waveguides, detectors, and
molecular sensing deployments,\cite{Petruci2025AnalChem} while portable
substrate-integrated hollow-waveguide systems coupled with thermal-desorption
preconcentrators have demonstrated trace gas quantification such as
$\mathrm{N_2O}$ detection at the parts-per-billion level via its fundamental
$\nu_3$ band near $2222\text{--}2177~\mathrm{cm^{-1}}$.\cite{Petruci2018SciRep}
These sensing opportunities form part of broader developments in TERA-MIR generation and detection, \cite{Pereira2015-pm} including nonlinear wave-mixing techniques for characterizing long-wavelength fields. \cite{Clerici2013-ig,Zhu2026-ta}
Within this spectral region, the $3.0\text{--}3.5~\mu\mathrm{m}$ window is accessible to
silicon-on-insulator (SOI) photonics: silicon is transparent in this range,
low-loss waveguides have been demonstrated, and fabrication and circuit-design
methods developed for silicon photonics can be adapted,~\cite{soref2010,zou2018,mashanovich2011,miller2017,shekhar2024}
alongside integrated p--i--n GeSn waveguide photodetectors targeting the
$3\text{-}\mu\mathrm{m}$ silicon-photonics band.~\cite{10.1021/acsphotonics.5c01382}
On-chip gas sensing in this window has been demonstrated using
strip and slot waveguides.\cite{zhao2022,yallew2023}
Several molecular targets motivate the development of components
covering this window. Ammonia exhibits N--H stretching absorption
near 3.0~$\mu$m, although the relevance of a device operating
from 3.0~$\mu$m depends on its overlap with selected
rovibrational lines on the long-wavelength side of the
band.\cite{woodward2019,gordon2022}
Complementary MIR approaches have used quantum-cascade-laser
photoacoustic spectroscopy near 9~$\mu$m to analyse ammonia
in water solutions.\cite{Apostolakis2024,Cousin2022-oq}
A further motivation comes from high-resolution terahertz
spectroscopy of urine vapours from patients receiving chemotherapy,
which identified nitriles that appeared or exhibited increased
numbers of absorption lines after treatment.\cite{Vaks2022Urine}
Several corresponding parent compounds, including benzonitrile,
aminoacetonitrile, acrylonitrile, and propionitrile, also exhibit
C--H stretching features within the 3.0--3.5~$\mu$m
window.\cite{Rajasekhar2022Benzonitrile,Bernstein2004Aminoacetonitrile,NISTWebBook}
These features motivate investigation of complementary integrated
MIR sensing approaches; their selectivity and sensitivity in
urine-vapour mixtures, and their clinical significance, require
separate validation. The present study addresses a passive coupling
component; a gas sensor would additionally require a waveguide
region designed for interaction with the analyte.
Spectroscopic and interferometric circuits require passive
splitters with controlled loss and splitting ratio over the
wavelengths of interest.\cite{torres2024}
Reported broadband MIR implementations include rib-dispersion
directional couplers,\cite{dong2018} adiabatic mode-evolution
splitters,\cite{sia2019} and subwavelength-grating
multimode-interference couplers.\cite{stirling2021}
The operating ranges compared in this work lie above
3.1~$\mu$m, motivating components that extend towards
3.0~$\mu$m while retaining low loss and compact access
structures. These approaches control the wavelength dependence
through different modal mechanisms. In particular, mode-evolution
designs transform an asymmetric waveguide pair towards a symmetric
pair by following a local supermode.\cite{sia2019}
Suppressing transitions between local supermodes can, however,
require a long taper.
Fast quasi-adiabatic (FAQUAD) dynamics addresses this length
requirement by tailoring the taper rate to maintain a constant
local adiabaticity parameter.\cite{martinez2015,martinez2017}
This method has previously been applied to SOI 3-dB couplers~\cite{hung2019,hung2022}. Here, we investigate a FAQUAD width-asymmetry taper for the
3.0--3.5~$\mu$m window, with particular attention to the
response of the complete device, including its access bends.
Access structures are important because neighbouring arms
continue to couple as their separation changes outside the
nominal coupling section. For a uniform symmetric coupler,
such contributions modify the phase accumulated between its
supermodes and can alter the splitting response even when
the isolated coupling section has a small differential group
index. Near-infrared group-index-matched implementations have
incorporated large-radius S-bends and slab transitions into
their designs.\cite{gupta2017,ramesh2019}
In the MIR, Dong et al.\ reported strong coupling in the S-bend
regions of rib couplers and accounted for it through fabricated
arrays of coupling lengths.\cite{dong2018}
These results motivate an explicit assessment of access coupling
when designing compact MIR splitters.
The optical state leaving a mode-evolution taper provides a
different way to consider this problem. In an ideal symmetric
two-mode section, a single even or odd supermode retains equal
arm powers as it accumulates phase. A coherent mixture of the
two supermodes can instead redistribute power between the arms.
This distinction suggests that a taper approaching a
single-supermode output may accommodate residual coupling in
compact access structures. Its performance must nevertheless
be evaluated in the complete geometry, where asymmetry,
radiation, and mode conversion can also contribute.
In this work, we propose a FAQUAD silicon 3-dB coupler on
500~nm SOI with silica cladding and compact Euler access
S-bends. We also examine a group-index-matched rib
implementation whose coupling length is retained from its
isolated-section design. The rib device serves as a diagnostic
example of uncompensated access coupling, rather than an
optimized reference for group-index engineering. The two
implementations have different transition geometries, and
each is evaluated with its complete access response.
Three-dimensional finite-difference time-domain simulations
predict excess loss below 0.16~dB and imbalance within
$\pm1.3$~dB for the specified input of the complete
117.8~$\mu$m FAQUAD device across 3.0--3.5~$\mu$m.
The study establishes its simulated splitting performance
with compact access bends and examines its sensitivity to
separately applied systematic geometric deviations.
\section{Results}
\subsection{Device configurations, platform and performance metrics}
Both designs use a 500~nm silicon device layer with silica cladding and operate in the
fundamental TE-like mode over the 3.0--3.5~$\mu$m window. The design wavelength is
3.3~$\mu$m, the coupling gap is $G=0.20~\mu$m, and the strip ports are 1.15~$\mu$m wide.

The two implementations are used to examine complete-device behaviour under compact access geometries. Design~1 retains the coupling length selected for its isolated uniform section and illustrates the consequences of adding access structures without retuning that length. It is therefore a diagnostic example of uncompensated access coupling, rather than a fully optimized rib reference. Design~2 is the proposed FAQUAD splitter.

\begin{figure}[!htbp]
\centering
\includegraphics[width=0.90\linewidth]{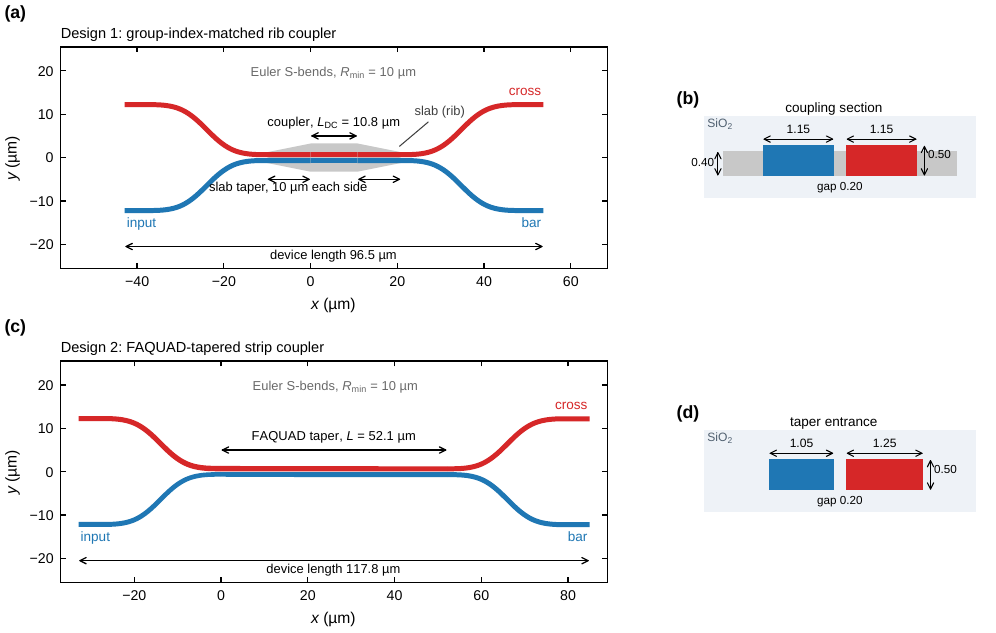}
\caption{Layouts of the two complete devices, drawn from their GDS files. (a) Design~1: group-index-matched rib coupler with straight slab tapers and strip Euler S-bends. (b) Cross-section of its coupling section; grey denotes the rib slab. (c) Design~2: FAQUAD-tapered strip coupler. (d) Its cross-section at the taper entrance. Fundamental TE excitation enters the lower arm (blue); its continuation defines the bar port. Cross-section dimensions are in $\mu$m, and both devices are clad in silica.}
\label{fig:layouts}
\end{figure}

Figure~\ref{fig:layouts} shows the two device configurations. Design~1 uses a uniform rib
coupling section connected to strip access waveguides through straight rib-to-strip slab
tapers. Design~2 uses a fully etched strip coupling section whose arm widths evolve from
an asymmetric pair to a symmetric pair through a FAQUAD taper. Both layouts use Euler
S-bends to connect the coupling section to the input and output ports. Light is launched
into the lower input arm, whose continuation defines the bar port; the other output is the
cross port.

Unless otherwise stated, spectra are reported for lower-input excitation. The complete FAQUAD device is additionally evaluated for upper-input excitation in Figure~\ref{fig:compinput}c--f.
The output labels remain fixed throughout: bar denotes the lower
output and cross the upper output. Full characterization for
interferometric use additionally requires the relative phases
of the complex transmission coefficients.

We normalize the fundamental-mode powers at the bar and cross outputs, $T_\mathrm{bar}$
and $T_\mathrm{cross}$, to the launched power and define excess loss, imbalance and
cross-port splitting ratio as
\begin{equation}
\El=-10\log_{10}\!\left(T_\mathrm{bar}+T_\mathrm{cross}\right),\qquad
\Ib=10\log_{10}\!\left(\frac{T_\mathrm{bar}}{T_\mathrm{cross}}\right),\qquad
K=\frac{T_\mathrm{cross}}{T_\mathrm{bar}+T_\mathrm{cross}}.
\label{eq:metrics}
\end{equation}
Equal splitting gives $\Ib=0$~dB. The ratio $K$ is normalized to transmitted fundamental-mode power, while $\El$ measures its deficit relative to launched power. We distinguish isolated-section models, which describe local splitting, from complete-device FDTD, which includes transitions, bends, ports and their associated losses.

\subsection{Group-index-matched rib coupler}

For a symmetric uniform waveguide pair, the coupling phase is $\phi=\pi\Delta n
L/\lambda$, where $\Delta n=n_\mathrm{even}-n_\mathrm{odd}$ and $L$ is the coupling
length. Differentiating the splitting ratio $K=\sin^2\phi$ gives
\begin{equation}
\frac{d\phi}{d\lambda}=-\frac{\pi L}{\lambda^2}\left[\Delta n-\lambda\frac{d\Delta n}{d\lambda}\right]=-\frac{\pi L}{\lambda^2}\,\Dng,\qquad
\frac{dK}{d\lambda}=\sin(2\phi)\,\frac{d\phi}{d\lambda}.
\label{eq:dng}
\end{equation}
At the first 3-dB point, $\phi=\pi/4$, the spectral slope is proportional to the
differential group index $\Dng$. Exact matching, $\Dng=0$, therefore removes the first-order wavelength dependence of the isolated uniform section at the matching wavelength.\cite{dong2018,gupta2017} A small nonzero $\Dng$ reduces the local spectral slope but does not impose wavelength independence on the complete device.

\begin{figure}[!htbp]
\centering
\includegraphics[width=0.90\linewidth]{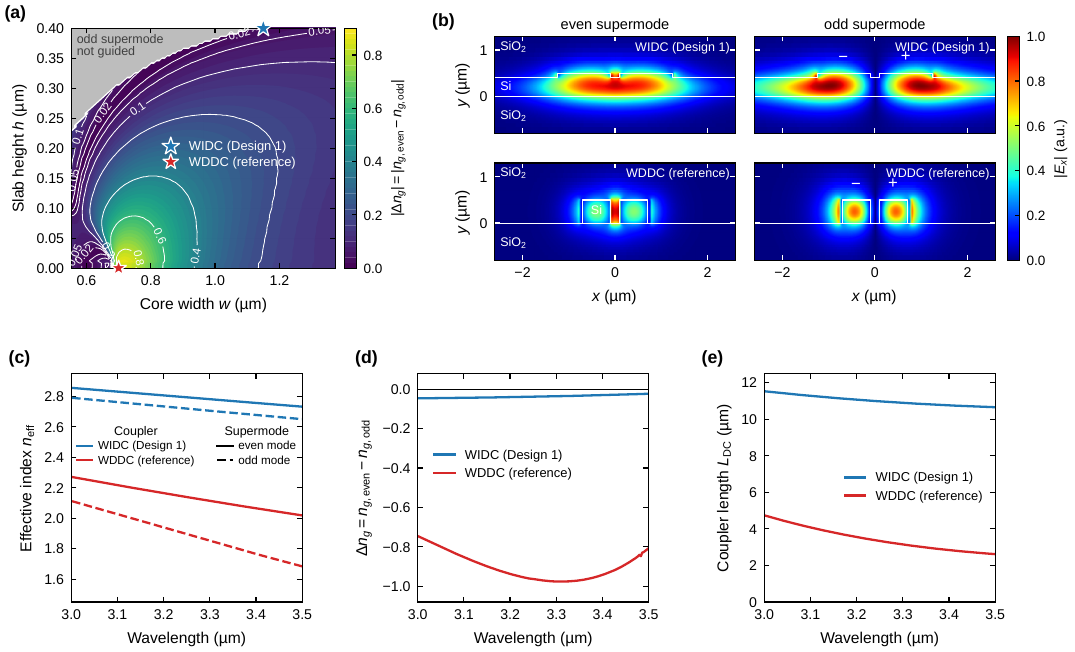}
\caption{Group-index-matched rib coupler and strip reference on 500~nm SOI ($G=0.20~\mu$m). (a) Magnitude of the differential group index, $|\Dng|$, versus width $w$ and slab height $h$ at 3.3~$\mu$m. Stars mark the rib design $(1.15,0.40)~\mu$m and strip reference $(0.70,0)~\mu$m. Grey denotes odd-supermode non-retrieval. (b) Supermode $|E_x|$ at 3.3~$\mu$m; white lines mark boundaries and signs indicate polarity. (c--e) Effective indices, signed $\Dng$ and 3-dB coupling length. Solid/dashed curves in (c) denote even/odd modes.}
\label{fig:rib}
\end{figure}

Figure~\ref{fig:rib}a shows the magnitude of $\Dng$ versus core width $w$ and slab height
$h$ at the design wavelength. We select $(w,h)=(1.15,0.40)~\mu$m, corresponding to a
100~nm ridge etch. A fully etched 0.70~$\mu$m strip pair provides the reference. The rib
supermodes extend into the slab (Figure~\ref{fig:rib}b), and the odd supermode approaches
the slab index at the long-wavelength end. This weak confinement is a trade-off of the
selected cross-section.

For the selected rib pair, $\Dng$ varies from $-0.046$ to $-0.023$ and the 3-dB length
$L_\mathrm{DC}=\lambda/(4\Delta n)$ varies from 11.5 to 10.7~$\mu$m across the window.
With $L_\mathrm{DC}=10.82~\mu$m, the calculated isolated-section splitting ratio is
0.452--0.512. The strip reference gives 0.16--0.47 at a fixed 2.5~$\mu$m length. These
values describe the isolated coupling sections. The selected differential group index is small but nonzero. Section~\ref{sec:complete} evaluates the effect of adding transitions and bends without reoptimizing the rib coupling length.

\subsection{Fast quasi-adiabatic strip coupler}
\label{section2.3}
Design~2 uses fully etched strip widths $w_1(z)=w+\delta(z)$ and $w_2(z)=w-\delta(z)$. The
half-width asymmetry $\delta$ decreases from its input value $\delta_0$ to zero by
tapering the outer edges, while the coupling gap remains fixed. In the adiabatic limit, an
input aligned with a local supermode evolves toward an equal-power supermode of the
symmetric pair. Excitation of the isolated narrow arm generally launches a superposition of the two local supermodes; increasing the initial detuning reduces the unwanted admixture. The taper is designed to evolve the dominant component toward the corresponding supermode of the symmetric pair. Finite-length evolution, launch admixture and the access structures can all shift the final splitting from 50:50.

The coupled-mode equations, local-supermode basis and FAQUAD profile construction are given in Methods, Eqs.~\ref{eq:cmt}--\ref{eq:envelope}. The local adiabaticity parameter is $\epsilon=|d\theta/dz|/\Omega$, where $\theta$ is the mixing angle and $\Omega$ the local supermode splitting.

This distinction explains why the optical state, rather than the power ratio alone, matters for access coupling. In an ideal symmetric two-mode section, a single even or odd supermode retains equal arm powers while accumulating phase. A coherent mixture of these supermodes can instead change its arm powers as their relative phase evolves. This provides a rationale for seeking a nearly single-supermode taper output; it does not imply immunity to asymmetry, radiation or mode conversion in the actual bends.

\begin{figure}[!htbp]
\centering
\includegraphics[width=0.90\linewidth]{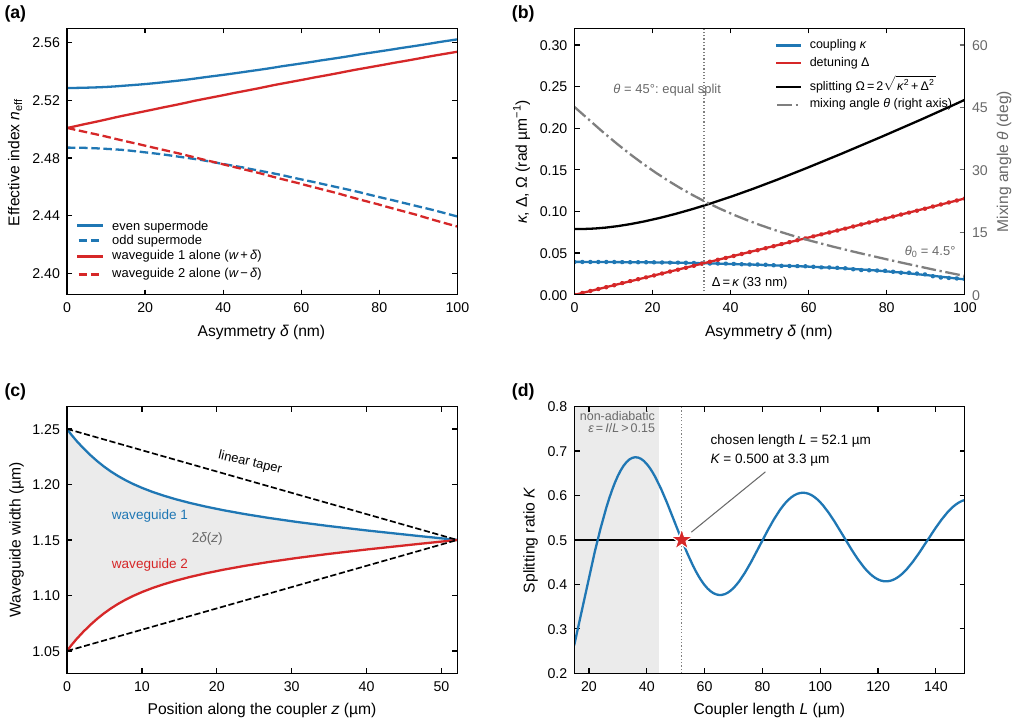}
\caption{FAQUAD strip-coupler design at 3.3~$\mu$m ($w=1.15~\mu$m, $G=0.20~\mu$m). (a) Effective indices of the local supermodes and isolated-arm modes versus asymmetry $\delta$. (b) Extracted coupling, detuning, supermode splitting and mixing angle (right axis); points are modal data and lines are fits. For nonzero asymmetry, the branches labelled even and odd in (a) denote their continuation from the symmetric endpoint; strict parity applies only at $\delta=0$. (c) FAQUAD and linear arm-width profiles of equal length; shading denotes $2\delta(z)$. (d) Splitting ratio calculated by propagating Eq.~\ref{eq:cmt} through the central taper at 3.3 $\mu$m, excluding the access structures, versus taper length. Shading marks $\epsilon>0.15$, excluded by the selected design criterion rather than by a universal adiabaticity threshold. The chosen length is 52.1~$\mu$m.}
\label{fig:faquad}
\end{figure}

For the present device, we use $w=1.15~\mu$m and $\delta_0=0.10~\mu$m, giving input widths
of 1.25 and 1.05~$\mu$m. FDE calculations at 3.3~$\mu$m give $\kappa$ decreasing from
0.040 to 0.018~rad~$\mu$m$^{-1}$ as $\delta$ increases from zero to 100~nm, while $\Delta$
rises to 0.116~rad~$\mu$m$^{-1}$ (Figure~\ref{fig:faquad}a,b). The input mixing angle is
approximately $4.5^\circ$, corresponding to 99.4\% population in the intended supermode for ideal isolated-arm launch at the taper entrance within the two-mode model. This value does not include the preceding input bends, which can modify the launched state.

For the fitted modal data, $I=6.66~\mu$m. Figure~\ref{fig:faquad}c compares the resulting FAQUAD profile with a linear taper of equal length and identical endpoint widths and gap. The maximum $\epsilon L$ for the linear profile is 18.5~$\mu$m, so equal maximum local adiabaticity parameters at 3.3~$\mu$m require a linear taper approximately $18.5/6.66\simeq2.8$ times longer. This is a comparison of a local design criterion, rather than a demonstrated ratio of lengths at equal complete-device broadband performance.

We select the operating length by propagating Eq.~\ref{eq:cmt} at 3.3~$\mu$m along profiles stretched over 15--150~$\mu$m (Figure~\ref{fig:faquad}d). The crossing at $L=52.1~\mu$m is the first satisfying the chosen criterion $\epsilon\le0.15$. This threshold is a design choice rather than a universal boundary between adiabatic and non-adiabatic operation.

At the selected length, $\epsilon=0.128$. Propagating Eq.~\ref{eq:cmt} through the central taper at 3.3 $\mu$m, with ideal excitation of the narrow arm at the taper entrance, gives an unwanted-supermode population of 5$\times10^{-4}$ at the symmetric taper exit. This value is obtained from the coupled-mode solution; it is not extracted by decomposing a field from the complete-device FDTD simulation. The same central-section calculation gives a 5$\mu$m length interval with $K=0.45$--$0.55$.

A linear taper of the same length gives output fractions of 0.695 and 0.305, corresponding to an imbalance magnitude of 3.6~dB at the design wavelength.

These calculations support the selected FAQUAD profile within the isolated model. They do not establish broadband supermode purity of the complete device, whose power transmission is evaluated in Section~\ref{sec:complete}.

\subsection{Access S-bends and residual coupling}
\label{section2.4}
\label{sec:bends}

\begin{figure}[!htbp]
\centering
\includegraphics[width=0.90\linewidth]{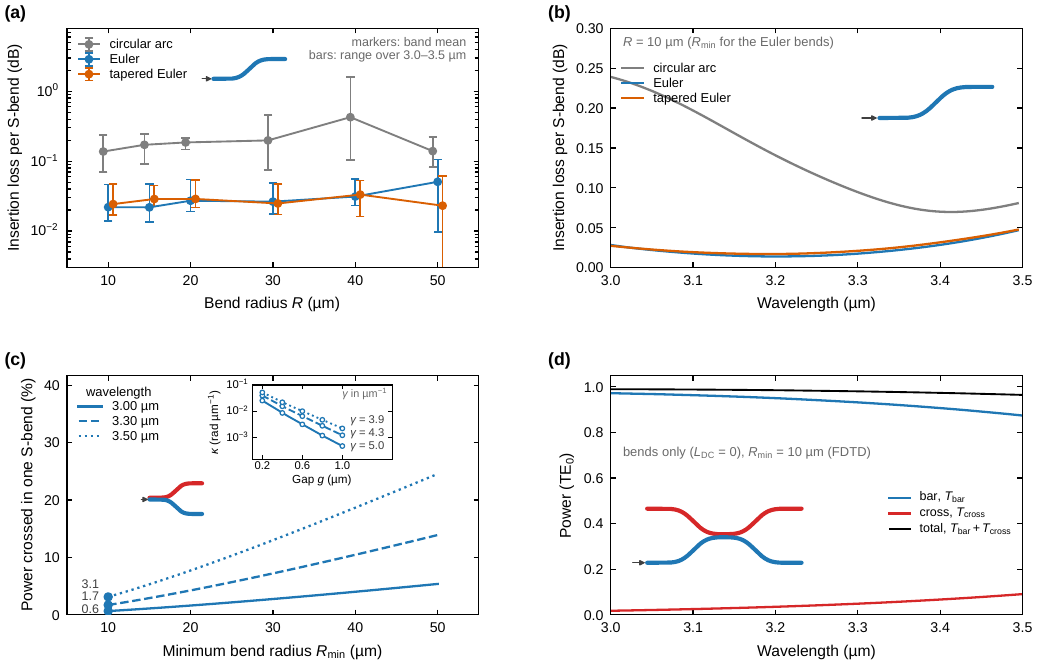}
\caption{Loss and residual coupling of access S-bends in 1.15~$\mu$m strips. (a) Single-bend FDTD loss versus circular radius $R$ or Euler minimum radius $R_\mathrm{min}$. Equal numerical radii give equal peak curvature and different footprints. Markers show the mean over 3.0--3.5~$\mu$m; bars show the spectral range. (b) Single-bend FDTD loss spectra at a radius parameter of 10~$\mu$m. (c) Modelled power crossing to the other arm in one Euler S-bend, $\sin^2\!\left(\int\kappa\,ds\right)$, versus its minimum radius, $R_\mathrm{min}=10$--50~$\mu$m, at 3.0, 3.3 and 3.5~$\mu$m; markers give the values at the selected $R_\mathrm{min}=10~\mu$m (\%). Inset: Lumerical FDE coupling of the symmetric strip pair versus gap, $\kappa=\pi(n_\mathrm{even}-n_\mathrm{odd})/\lambda$ (markers), with the log-linear interpolation used in the model (lines) and the decay constant $\gamma$ of a single-exponential fit over 0.20--1.00~$\mu$m. (d) Three-dimensional FDTD fundamental-mode bar, cross and summed transmissions for the bends-only structure ($L_\mathrm{DC}=0$) with the 0.20~$\mu$m junction gap. Arrows mark the excited arm.}
\label{fig:bends}
\end{figure}

Both devices use fully etched strip access waveguides. An alternative rib layout in which
the shallow rib continued into the bends gave 2.5--5.4~dB excess loss. Design~1 therefore
uses straight rib-to-strip slab tapers before the strip bends, as shown in Figure~\ref{fig:layouts}a. The access-structure analysis combines FDTD calculations of bend transmission and bends-only response with an FDE-based coupled-waveguide estimate of residual coupling. We compare circular, Euler and width-tapered Euler S-bends using single-bend
three-dimensional FDTD simulations of 1.15~$\mu$m strips (Figure~\ref{fig:bends}a,b). Each
bend turns by $45^\circ$ and returns to a parallel output axis. Radius parameters of 10,
15, 20, 30, 40 and 50~$\mu$m are simulated, where $R$ is the circular radius and
$R_\mathrm{min}$ the Euler minimum radius, and the transmission is projected onto the
fundamental TE mode. Equal radius parameters correspond to equal peak curvature, but the
families have different lengths and offsets. The comparison is therefore not at fixed
footprint. Euler curvature is continuous at the joints, unlike the circular construction;
the width-tapered variant widens to 1.25~$\mu$m near peak curvature. The Euler bends use a
triangle-wave curvature profile with peak curvature $1/R_\mathrm{min}$.

Residual interarm coupling is estimated from local FDE supermodes using the parallel-waveguide model described in Methods.

The band-mean insertion loss is 0.14--0.43~dB for the circular bends and 0.02--0.05~dB for
the Euler variants over the radii tested. We adopt the smallest studied Euler radius,
$R_\mathrm{min}=10~\mu$m, whose simulated single-bend loss is 0.014--0.047~dB across the
window. At this radius, one Euler S-bend spans 27.84~$\mu$m with an 11.53~$\mu$m lateral
offset, the footprint of a circular S-bend of radius about 19.7~$\mu$m.

The bend comparison selects a compact low-loss geometry from the tested families; it is not an optimization at fixed device area. The symmetric 1.15~$\mu$m pair used for the residual-coupling estimate is a reference structure. In particular, the width-asymmetric FAQUAD input bends and the rib-to-strip transitions are not represented by this symmetric-strip model.

The local decay constant of the interarm coupling decreases slightly with gap. A
single-exponential fit over 0.20--1.00~$\mu$m gives $\gamma=5.0$, 4.3 and
3.9~$\mu$m$^{-1}$ at 3.0, 3.3 and 3.5~$\mu$m, respectively. At these wavelengths,
$\kappa_0$ is 0.025, 0.039 and 0.052~rad~$\mu$m$^{-1}$, so the coupling approximately
doubles from the lower to the upper band edge. For the selected bend, the accumulated
coupling is 0.08, 0.13 and 0.18~rad per S-bend, giving modelled transfers of 0.6, 1.7 and
3.1\% of the power to the other arm (Figure~\ref{fig:bends}c).

For the bends-only reference structure ($L_\mathrm{DC}=0$, with a 0.20~$\mu$m junction gap), complete-structure FDTD gives cross-port powers of 1.7, 4.8 and 9.0\% of the launched power at 3.0, 3.3 and 3.5~$\mu$m, respectively, compared with model values of 2.5, 6.7 and 12.1\%. The model reproduces the spectral trend but overestimates the transfer. Under a symmetric, lossless two-mode interpretation, the aggregate FDTD response corresponds approximately to equivalent single-side transfers of 0.4, 1.3 and 2.4\%. These are inferred values, not independent single-bend FDTD measurements, and the modelled values in Figure~\ref{fig:bends}c exceed them at the three sampled wavelengths. Residual coupling and bend loss must therefore be assessed together, with complete-device FDTD providing the final power response.

One reported near-infrared group-index-matched implementation uses circular S-bends of $R=180~\mu$m at 1.55~$\mu$m, with a full power transfer accumulated on each side so that the two sides together restore the original arm-power distribution.\cite{ramesh2019} Applying the parallel-waveguide integration to the same circular branching geometry with the present strip modal data gives radii of approximately 26, 9.3 and 4.9~mm for full transfer on one side at 3.0, 3.3 and 3.5~$\mu$m, respectively. These geometry-specific estimates indicate that this particular phase-cancellation strategy becomes large and strongly wavelength dependent in the present platform; they do not exclude other compact access-compensation strategies.

A dual-mode FAQUAD coupler reported at 2~$\mu$m also uses large input-bend radii, 1513~$\mu$m, to keep supermode crosstalk near $-30$~dB.\cite{muratsubaki2025} Its different modal functionality precludes a direct equivalent-performance comparison with the present single-mode splitter. Here we instead retain compact Euler bends with $R_\mathrm{min}=10~\mu$m and evaluate their combined action with each coupling section.

\subsection{Complete-device geometry}

The selected coupling sections and access structures form the complete layouts shown in
Figure~\ref{fig:layouts}, with the dimensions specified below. Both
devices use 5~$\mu$m straight sections at the input and output ports and a port pitch of
24.4~$\mu$m.

Design~1 places the 10.82~$\mu$m rib coupling section between straight rib-to-strip slab
tapers, 10~$\mu$m long on each side, followed by the strip Euler bends. The total device
length is 96.5~$\mu$m, and the geometry requires two etch steps. Design~2 uses a single
full etch. Its input bends taper the equal-width ports to the 1.05 and 1.25~$\mu$m arms at
the entrance to the 52.1~$\mu$m FAQUAD section. The taper ends with symmetric 1.15~$\mu$m
arms, which connect to the output bends, giving a total device length of 117.8~$\mu$m.

The complete layouts are evaluated in Section~\ref{sec:complete}. They share the port pitch, nominal Euler geometry and port lengths, but their access regions are optically different: Design~1 includes coupled slab transitions and Design~2 has width-asymmetric input bends. The comparison therefore concerns these two implementations, with the full access response included in each simulation.

%


\subsection{Complete device performance}
\label{sec:complete}
\begin{figure}[!htbp]
\centering
\includegraphics[width=0.88\linewidth]{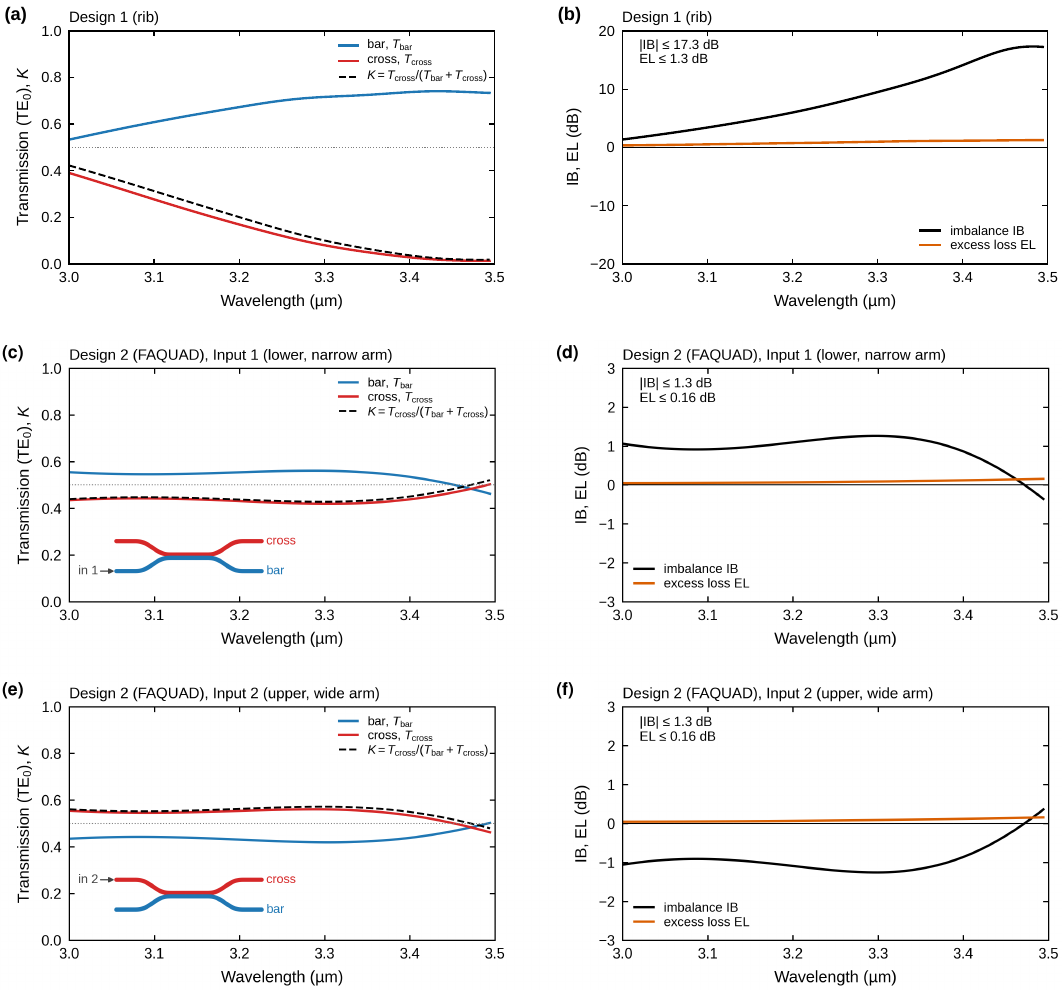}
\caption{Three-dimensional FDTD power responses of the complete devices.
(a,b) Design~1 (rib) for lower-input excitation.
(c,d) Design~2 (FAQUAD) for excitation of input~1, the lower arm, whose width at the taper entrance is 1.05~$\mu$m.
(e,f) Design~2 for excitation of input~2, the upper arm, whose width at the taper entrance is 1.25~$\mu$m.
(a,c,e) Fundamental-mode transmissions $T_\mathrm{bar}$ and $T_\mathrm{cross}$ and the normalized upper-output power fraction $K=T_\mathrm{cross}/(T_\mathrm{bar}+T_\mathrm{cross})$.
(b,d,f) Imbalance $\Ib$ and excess loss $\El$, defined in Eq.~\ref{eq:metrics}.
The output labels remain fixed for both launches: bar denotes the lower output and cross the upper output, as indicated in the insets.}
\label{fig:full}
\label{fig:compinput}
\end{figure}

The complete devices of Figure~\ref{fig:layouts} are simulated in three dimensions with Ansys Lumerical FDTD. These simulations include the FAQUAD coupling profile selected in Section~\ref{section2.3} and the access-bend geometry selected in Section~\ref{section2.4}, thereby evaluating their combined response.
Figure~\ref{fig:full} compares the complete-device responses of the two implementations. For the rib device, retaining the isolated-section coupling length exposes the effect of uncompensated access coupling. For the FAQUAD device, the simulation establishes the splitting performance with its compact access structures.

In the rib device the access structures dominate the response. Its splitting ratio ranges from 0.02 to 0.42, compared with 0.45--0.51 for the isolated section, with excess loss of 0.3--1.3~dB and a maximum imbalance of 17.3~dB. The rib-to-strip transitions run at the 0.20~$\mu$m gap, where the rib pair couples strongly ($\kappa\approx0.07$~rad~$\mu$m$^{-1}$), and the strip bends add the wavelength-dependent coupling of Figure~\ref{fig:bends}c. In an interference coupler every such phase shifts the splitting ratio directly, so at these wavelengths group-index matching of the coupling section must be complemented by an access phase designed into the coupling length.

The simulated results show that the proposed FAQUAD coupler operates with low loss and near-equal splitting across the whole window. The excess loss is below 0.16~dB, with a mean of 0.08~dB, and the imbalance stays within $\pm1.3$~dB over the full 500~nm bandwidth from 3.0 to 3.5~$\mu$m, in a single-etch device 117.8~$\mu$m long. 

The nominal spectra use the automatic mesh described in Methods. Refining the silicon-region step from 48.5~nm to 25 and 12.5~nm gives maximum imbalance magnitudes of 1.01 and 1.04~dB, compared with 1.26~dB for the automatic mesh (Methods, Section~\ref{sec:numerics}). The nominal performance values reported here retain the automatic-mesh results.

The splitting ratio remains between 0.43 and 0.52,
within $\pm0.07$ of equal splitting, with the
complete access response included in the simulation.

The port monitors also record the total power through their finite windows, which separates fundamental-mode transmission from light arriving in other forms. For the FAQUAD device, the total port power is 0.991, 0.989 and 0.982 at 3.0, 3.3 and 3.5~$\mu$m, and only 0.2, 0.9 and 1.8\% of the input reaches the ports outside the fundamental mode.

These totals closely match those of the bends-only
structure, consistent with the access bends making
a substantial contribution to the simulated loss
and with a small additional loss from the
FAQUAD taper.

The rib device delivers lower total port powers, 0.78--0.98, with 3.2--8.5\% of the input outside the fundamental mode, which points to mode conversion in its rib-to-strip transitions.

To assess whether the entrance asymmetry affects operation from either input, Figure~\ref{fig:compinput}c--f compares complete-device
three-dimensional FDTD simulations of the FAQUAD coupler for
fundamental TE excitation of the lower and upper input arms.

Conventional symmetric directional couplers, including reported rib-dispersion and group-index-matched implementations, employ
identical waveguides in the coupling region
\cite{dong2018,gupta2017,ramesh2019}.
For a layout with mirror symmetry between the two arms,
exchanging the excited input exchanges the output powers by
symmetry. The present FAQUAD device instead uses unequal arm
widths at the taper entrance, with the width asymmetry
progressively reduced to zero. Its response to excitation of
the two inputs is therefore assessed explicitly in the complete
geometry, including the access structures.
Despite this entrance asymmetry, the two launches yield nearly
complementary output-power spectra. With the physical output
labels held fixed, the input-2 transmissions reproduce the
input-1 transmissions with bar and cross exchanged, with
absolute differences no greater than $4\times10^{-4}$ in
transmission normalized to launched power. Correspondingly,
the imbalance spectra have opposite signs and agree in
magnitude to within 0.003~dB. For either input, the maximum
imbalance magnitude is approximately 1.26~dB across
3.0--3.5~$\mu$m, and the excess loss remains below 0.16~dB.
Thus, the complete device maintains the same near-equal
splitting quality and low excess loss for excitation of either
input, despite the unequal entrance widths. The complementary
power responses are consistent with an approximately lossless
two-mode transformation, which does not require mirror symmetry
between the arms. These simulations establish the power
response for both inputs; characterization of the relative
output phases would additionally be required to determine the
complex transmission matrix.

\FloatBarrier
\subsection{Benchmarking}
Table~\ref{tab:benchmark} compares the present couplers with reported silicon splitters beyond 2~$\mu$m, each under its source's own criterion. Among the devices listed in Table~\ref{tab:benchmark}, the proposed FAQUAD coupler is the only one whose reported operating window extends down to 3.0 $\mu$m.
The subwavelength-grating MMI of Stirling \textit{et al.} spans 628~nm above 3.1~$\mu$m.\cite{stirling2021} Compared with the dual-mode FAQUAD coupler at 2~$\mu$m, whose complete device is 555~$\mu$m long with millimetre-radius input bends,\cite{muratsubaki2025} the present single-mode device is 4.7 times shorter and covers a 500~nm band.

\begin{table}[!htbp]
\caption{Reported broadband silicon splitters beyond 2~$\mu$m under their source-specific performance criteria.}
\label{tab:benchmark}
\footnotesize\setlength{\tabcolsep}{3pt}
\resizebox{\linewidth}{!}{\begin{tabular}{llllllllc}\toprule
Reference & Principle & Bandwidth & Band range & Imbalance & Excess loss & Coupling & Device & Etch,\\
 & & (nm) & ($\mu$m) & & & section ($\mu$m) & ($\mu$m) & E/S\\\midrule
Dong 2018\cite{dong2018} & rib dispersion & 220$^a$ & 3.67--3.89 & $\le2.7$~dB$^b$ & $0.52\pm0.18$~dB & 18 & n.r. & 2, E\\
Muratsubaki 2025\cite{muratsubaki2025} & FAQUAD, dual-mode & 80 & 2.06--2.14 & $\pm0.58$~dB & $<0.01$~dB & 425 (taper) & 555 & 1, S\\
Sia 2019\cite{sia2019} & adiabatic & $>230$ & 3.66--3.89 & n.r. & 0.11--0.6~dB & 12 (taper) & 12$^c$ & 1, E\\
Stirling 2021\cite{stirling2021} & SWG MMI & 628 & 3.1--3.7 & $\le0.5$~dB & $\le1$~dB & 25.6 (MMI) & 52$^c$ & 1, E\\
This work, Design 1 & $\Dng$ matching, rib & 500$^a$ & 3.0--3.5 & $\le17.3$~dB & $\le1.3$~dB & 10.8 (coupler) & 96.5 & 2, S\\
This work, Design 2 & FAQUAD, strip & 500 & 3.0--3.5 & $\pm1.3$~dB & $\le0.16$~dB & 52.1 (taper) & 117.8 & 1, S\\\bottomrule
\end{tabular}}
\par\smallskip
\raggedright\footnotesize Etch: guiding-layer etch steps. E/S: experimental (E) or simulated (S). n.r.: not reported. Bandwidths, band ranges and imbalance limits follow the cited sources. Coupling section: straight coupler, adiabatic taper or MMI section. Device: total length including access S-bends, tapers and ports, as given by each source; the present devices include their Euler S-bends and 5~$\mu$m ports. $^a$~Evaluated span, not a qualifying 3-dB bandwidth. $^b$~Read from Fig.~5(b) of the source for its best 50:50 device (18~$\mu$m coupler, 120~nm etch, 400~nm silicon): the coupling ratio falls from about 0.57 to 0.35 over 3.67--3.89~$\mu$m. The source quotes an 85~nm window (3.67--3.755~$\mu$m) within 45:55--55:45, i.e.\ $\pm0.87$~dB. $^c$~Footprint length including the input and output tapers.
\end{table}

\FloatBarrier
\subsection{Fabrication tolerance}
\begin{figure}[!htbp]
\centering
\includegraphics[width=0.90\linewidth]{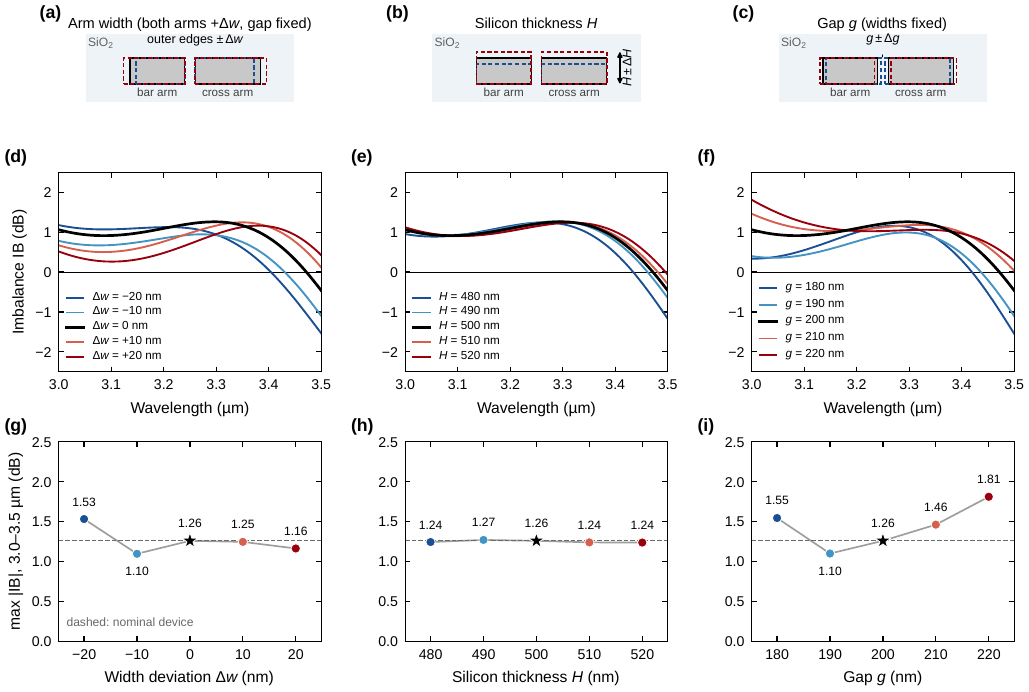}
\caption{Fabrication tolerance of the complete FAQUAD device from three-dimensional FDTD, with one parameter changed at a time. (a--c) Cross-sections at the taper entrance (bar arm 1.05~$\mu$m, cross arm 1.25~$\mu$m, gap 0.20~$\mu$m, $H=0.50~\mu$m) indicating the varied parameter: both arm widths with the gap fixed, silicon thickness, and gap with the widths fixed. Dashed outlines show negative (blue) and positive (red) deviations, drawn six times larger than the largest simulated value. (d--f) Imbalance spectra; black is the nominal device. (g--i) Maximum $|\Ib|$ over 3.0--3.5~$\mu$m versus deviation; the star and dashed line mark the nominal device.}
\label{fig:fab}
\end{figure}

We assessed the fabrication sensitivity of the FAQUAD device by repeating its complete-device Lumerical FDTD simulation with one geometric parameter changed at a time (Figure~\ref{fig:fab}). The width set adds $\Delta w=\pm10$ and $\pm20$~nm to both arms along the whole device, including taper, bends and ports, while keeping the gap at 0.20~$\mu$m. The thickness set changes the silicon layer to $H=480$--520~nm, and the gap set changes the coupling gap to $g=180$--220~nm with the arm widths fixed. All other settings, including mesh, source and monitors, are those of the nominal simulation of Section~\ref{sec:complete}, which forms the mid point of each set.

Over 3.0--3.5~$\mu$m, none of the twelve deviated devices exceeds a maximum imbalance of 1.81~dB, compared with 1.26~dB for the nominal device, and the excess loss remains below 0.17~dB (Figure~\ref{fig:fab}g--i). The silicon thickness does not have a significant impact on the performance: the maximum imbalance stays between 1.24 and 1.27~dB and remains near 3.3~$\mu$m. Width changes of $\pm20$~nm give 1.10--1.53~dB; narrower arms increase the long-wavelength transfer to the cross port, giving $-1.53$~dB at 3.5~$\mu$m for $\Delta w=-20$~nm. The gap is the most sensitive parameter. A 180~nm gap moves the maximum to the long band edge ($-1.55$~dB at 3.5~$\mu$m), whereas gaps of 210 and 220~nm move it to the short edge, where the bar port dominates ($+1.46$ and $+1.81$~dB at 3.0~$\mu$m). The nominal 200~nm gap thus lies close to the balance between the two band edges; within the simulated set, 190~nm gives the smallest value, 1.10~dB.

The splitting ratio at the 3.3~$\mu$m design wavelength varies only between 0.428 and 0.447 across all sets. The deviations act mainly at the band edges, where $K$ ranges from 0.48 to 0.59 at 3.5~$\mu$m and from 0.40 to 0.48 at 3.0~$\mu$m. This follows the mechanism identified in Section~\ref{sec:bends}: weaker confinement or a narrower gap strengthens the coupling accumulated in the undetuned access bends, which grows with wavelength and raises $K$ at the long band edge. 
Across the twelve separately applied systematic deviations, the maximum imbalance magnitude remains at or below 1.81 dB and the excess loss below 0.17 dB. These results indicate tolerance to the tested common-width, thickness and gap variations; differential arm-width errors and simultaneous parameter variations were not assessed by complete-device FDTD.

Two further deviations were not simulated in three dimensions. A differential width error leaves a residual half-width asymmetry $\delta$ at the taper exit, where the design assumes symmetry; in the local adiabatic model at 3.3~$\mu$m, residual values of 2 and 5~nm give approximately $K=0.47$ and 0.43. For the rib pair, the eigenmode sweep gives less than 2\% coupling change for a $\pm50$~nm width change, whereas an 8~nm slab-height reduction raises the coupling by approximately 5\%, so the shallow-etch depth is the critical variable of that cross-section. 

\section{Discussion}

We have presented a broadband silicon 3-dB directional coupler
combining FAQUAD mode evolution with compact Euler access
S-bends on a 500~nm SOI platform. Three-dimensional FDTD
simulations of the complete device predict excess loss below
0.16~dB and power imbalance within $\pm1.3$~dB across the
3.0--3.5~$\mu$m mid-infrared window for excitation of either input.
The single-etch layout integrates a 52.1~$\mu$m coupling taper
with access bends of 10~$\mu$m minimum radius, giving a total
device length of 117.8~$\mu$m.
Local eigenmode and coupled-mode calculations provide the
basis for tailoring the width-asymmetry profile. At the
3.3~$\mu$m design wavelength, the FAQUAD profile reduces
the required taper length by a factor of approximately 2.8
relative to a linear profile at the same maximum local
adiabaticity parameter. Complete-device simulations then
evaluate the combined response of the taper and access
structures, predicting near-equal splitting throughout the
500~nm operating window.
The group-index-matched rib implementation, evaluated with
its isolated-section coupling length retained, illustrates
how coupling accumulated in transitions and bends can
substantially modify a locally flattened splitting response.
This diagnostic example emphasizes the importance of
including the access structures when designing and assessing
compact broadband couplers.
The proposed FAQUAD device also maintains low loss and
near-equal splitting under the tested systematic geometric
variations. Separately applied deviations of $\pm10$ and
$\pm20$~nm in common arm width, silicon thickness, or coupling
gap give a maximum imbalance magnitude of 1.81~dB and excess
loss below 0.17~dB. Together, these results support the
FAQUAD implementation as a compact building block for
broadband mid-infrared photonic circuits extending to
3.0~$\mu$m.

\section{Methods}
\subsection{Simulation workflow}
Local modal calculations use the finite-difference eigenmode (FDE) solver of Ansys Lumerical MODE. For the FAQUAD coupling section, a sweep of the local arm widths provides the modal data used to determine the coupled-mode parameters and construct the taper profile. Propagation of the coupled-mode equations through this central section determines its length-dependent splitting and output supermode populations (Section~\ref{section2.3}). Access structures are assessed separately using three-dimensional finite-difference time-domain (FDTD) simulations of bend transmission and an FDE-based estimate of residual interarm coupling (Section~\ref{section2.4}). Finally, three-dimensional FDTD simulations evaluate the assembled devices, including the coupling section and access structures (Section~\ref{sec:complete}). Silicon and silica are described by the Palik data of the Lumerical material database, and perfectly matched layers terminate the simulation domains.

\subsection{Coupled-mode model and FAQUAD profile}
Within a two-mode coupled-mode approximation, $a(z)$ and $b(z)$ denote the amplitudes in the isolated wider and narrower arms, respectively. For the specified excitation, the narrower arm continues to the bar port and the wider arm to the cross port. Their evolution is described by
\begin{equation}
i\frac{d}{dz}\begin{pmatrix}a\\ b\end{pmatrix}=
\begin{pmatrix}\bar\beta+\Delta & \kappa\\ \kappa & \bar\beta-\Delta\end{pmatrix}
\begin{pmatrix}a\\ b\end{pmatrix},\qquad
\Delta=\tfrac12\left(\beta_1-\beta_2\right),\quad \Omega=2\sqrt{\kappa^2+\Delta^2}.
\label{eq:cmt}
\end{equation}
Here $\bar\beta$ is the mean propagation constant of the isolated arms, $\Delta$ is half
their propagation-constant detuning, $\kappa$ is the coupling coefficient and $\Omega$ is
the local supermode splitting. The eigenvectors are rotations of the arm basis through the
mixing angle $\theta$, with $\tan(2\theta)=\kappa/\Delta$. We denote the local supermodes
by $+$ and $-$; strict even/odd parity applies only when $\delta=0$. The input mixing
angle is $\theta_0=\theta(\delta_0)$, and the symmetric endpoint corresponds to
$\theta=\pi/4$.

Writing the field in the local-supermode basis, with amplitudes $c_+$ and $c_-$, gives the
propagation equation after removal of the common propagation phase,
\begin{equation}
i\frac{d}{dz}\begin{pmatrix}c_+\\ c_-\end{pmatrix}=
\begin{pmatrix}\Omega/2 & i\theta'\\ -i\theta' & -\Omega/2\end{pmatrix}
\begin{pmatrix}c_+\\ c_-\end{pmatrix},\qquad
\epsilon(z)\equiv\frac{|\theta'(z)|}{\Omega(z)},
\label{eq:local}
\end{equation}
where $\theta'=d\theta/dz$. Adiabatic evolution requires the local parameter $\epsilon$ to
be small. In a linear taper its maximum occurs near the symmetric end, where the mixing
angle changes most rapidly relative to the supermode splitting. The FAQUAD prescription
keeps this parameter constant by choosing the local taper rate
accordingly,\cite{martinez2015,martinez2017}
\begin{equation}
\frac{d\theta}{dz}=\epsilon\,\Omega(z)\;\Rightarrow\;
z(\delta)=\frac{1}{\epsilon}\int_{\delta}^{\delta_0}\frac{|d\theta/d\delta'|}{\Omega(\delta')}\,d\delta',\qquad L=\frac{I}{\epsilon},
\label{eq:faquad}
\end{equation}
with the profile integral
\begin{equation}
I=\int_0^{\delta_0}\frac{|d\theta/d\delta|}{\Omega}\,d\delta=\int_{\theta_0}^{\pi/4}\frac{d\theta}{\Omega(\theta)}.
\label{eq:integral}
\end{equation}
The modal dependence on $\delta$ determines the normalized taper shape, while the chosen
length sets $\epsilon=I/L$.

The modal data used to construct the FAQUAD profile are obtained from an FDE sweep of the local cross-sections of the central coupling section at the 3.3 $\mu$m design wavelength, varying the arm widths through $\delta$ while keeping the coupling gap fixed. These data determine $\kappa(\delta)$, $\Delta(\delta)$, $\Omega(\delta)$, and $\theta(\delta)$, from which the taper profile is constructed using Eqs.~\ref{eq:faquad}-\ref{eq:integral}.
 Consequently, the prescribed $\epsilon$ is constant along the ideal taper at that wavelength within this model; it need not remain constant at other wavelengths or after geometric perturbations. Broadband performance is assessed separately using the complete-device simulations.

The finite-length response also depends on launch admixture and the phase accumulated along the isolated taper. For constant $\epsilon$, Eq.~\ref{eq:local} has constant coefficients when written in the accumulated-phase coordinate, with endpoint value $\Phi=\int_0^L\Omega(z)\,dz$. For launch into the narrow arm, the leading-order splitting response in $\epsilon$ and $\theta_0$ is
\begin{equation}
K(L)-\frac12\simeq-\epsilon\sin\tilde\Phi-\sin\theta_0\cos\tilde\Phi,\qquad
\tilde\Phi=\sqrt{1+4\epsilon^2}\,\Phi,\quad \epsilon=\frac{I}{L}.
\label{eq:envelope}
\end{equation}
The two terms describe non-adiabatic coupling and launch admixture. They produce
oscillations around equal splitting, with an approximate envelope
$\sqrt{\epsilon^2+\sin^2\theta_0}$. A crossing of $K=0.5$ alone therefore does not
establish a pure-supermode exit.

\subsection{Residual coupling model}
To estimate residual interarm coupling, we obtain the coupling coefficient of a symmetric
pair of 1.15~$\mu$m strips from its even and odd supermodes as
$\kappa=\pi(n_\mathrm{even}-n_\mathrm{odd})/\lambda$. The FDE calculations use gaps
$g=0.20$, 0.40, 0.60, 0.80 and 1.00~$\mu$m. Between these gaps $\ln\kappa$ is interpolated
linearly, and beyond 1.00~$\mu$m it is extended with the slope of the last interval. The coupling is integrated along the opening gap to define an effective phase $\int\kappa\,ds$, where $s$ is arclength. For an ideal lossless, phase-matched two-mode pair excited in one arm, the corresponding crossed power fraction is $\sin^2\!\left(\int\kappa\,ds\right)$. We use this parallel-waveguide approximation to estimate the spectral trend of residual coupling; it does not include curvature-induced detuning or radiation. A
single-exponential fit, $\kappa(g)=\kappa_0\exp[-\gamma(g-G)]$, provides an approximate
description of the gap dependence; the numerical integration uses the interpolated modal
data.

\subsection{Numerical settings and mesh sensitivity}
\label{sec:numerics}

    Our numerical approach builds on previous near-infrared silicon-photonics design studies using Lumerical simulations,\cite{Zafar2020-ei} together with experimental demonstrations of related polarizers and adiabatically bent waveguide arrays.\cite{Zafar:22,Zafar:23,Zafar2023-um}. These studies provide experience in modelling polarization-dependent transmission, bend loss and interwaveguide coupling, all relevant to the present device. Comparisons with other reported polarization-control components are discussed in Ref.~\cite{Zafar2024-mz}. For the present MIR coupler, we additionally assess mesh sensitivity through successive spatial refinement to quantify its effect on the predicted transmission and splitting imbalance.
The complete-device three-dimensional FDTD simulations used an
automatic non-uniform mesh with mesh accuracy~3 and a minimum
permitted mesh step of 2.5~nm. The automatic non-uniform mesh setting produced longitudinal and lateral mesh steps of $48.5$~nm across the two-arm region, giving approximately four
cells close to the 200~nm coupling gap. Away from the waveguides in the z direction, the mesh was graded with a factor of $\sqrt{2}$ to approximately 0.11~$\mu$m in the silica cladding.

Perfectly matched layers (PMLs) terminated the simulation domain.
The vertical boundaries were located 1.9~$\mu$m above and below
the silicon layer, and the lateral boundaries were 4.3 and
5.8~$\mu$m beyond the outer edges of the upper and lower ports,
respectively. The input and output waveguides extended through
the longitudinal boundaries, with the mode source positioned
1~$\mu$m inside the input boundary. The simulation temperature
was set to 300~K. The maximum simulation duration was 200~ps,
with an automatic shutoff threshold of $10^{-5}$ for the FAQUAD
device and the rib device. The FAQUAD simulation reached its shutoff threshold after 2.95~ps.

\begin{figure}[!htbp]
\centering
\includegraphics[width=0.90\linewidth]{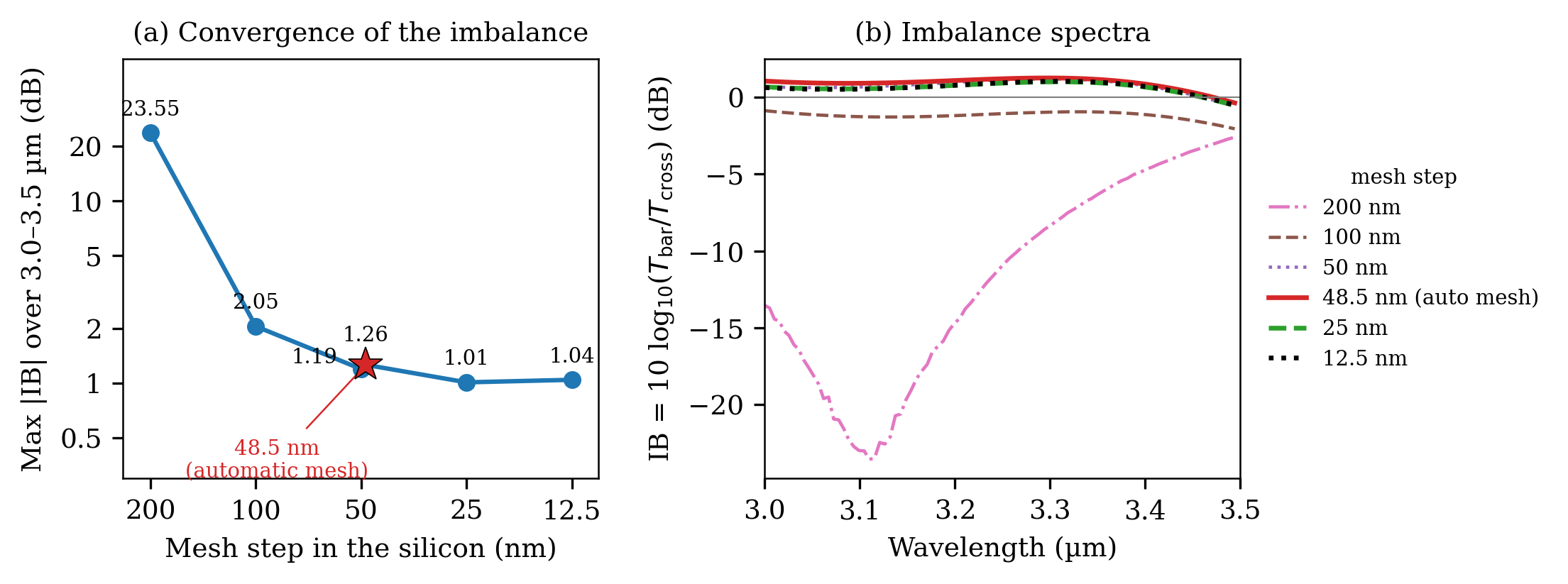}
\caption{Sensitivity of the complete FAQUAD-device imbalance to the mesh step in the three-dimensional FDTD solver. (a) Maximum imbalance magnitude over 3.0--3.5 $\mu$m versus the mesh step in the silicon; both axes are logarithmic. The star marks the automatic non-uniform mesh (48.5 nm) used for the results in this work; the 50, 100 and 200 nm steps were set through the minimum mesh step, and the 25 and 12.5 nm steps through a mesh override region over the silicon. (b) Corresponding imbalance spectra; the automatic-mesh spectrum (red) follows the converged 12.5 nm spectrum with a small upward offset.}
\label{fig:numconv}
\end{figure}

Figure~\ref{fig:numconv} shows the sensitivity of the complete FAQUAD device to the mesh step in the silicon. The automatic non-uniform mesh of the solver sets a step of 48.5 nm in the silicon and the coupling gap. Finer steps of 25 and 12.5 nm give maximum imbalance magnitudes of 1.01 and 1.04 dB. Their transmissions differ by less than 0.003 and their imbalance spectra by less than 0.05 dB, indicating convergence over the tested refinement range. The automatic mesh gives a maximum imbalance of 1.26 dB, about 0.2 dB above the converged value, and an excess loss of 0.16 dB compared with 0.09 dB. As Figure~\ref{fig:numconv}b shows, its imbalance spectrum has the same shape as the converged one: the minimum near 3.08 $\mu$m, the maximum near 3.30 $\mu$m and the zero crossing near 3.46 $\mu$m all lie within 0.02 $\mu$m of the converged positions, and the curve is shifted upward by only 0.15--0.43 dB across the band. The automatic mesh therefore reproduces the spectral response of the device and slightly overestimates its imbalance. The performance reported with the automatic mesh is therefore slightly conservative. Coarser mesh steps of 50, 100 and 200 nm give maximum imbalance magnitudes of 1.19, 2.05 and 23.55 dB, respectively. The 50 nm result remains within 0.15 dB of the converged value, whereas the two coarser settings, which leave only about two and one cells across the gap, substantially alter the spectral response.

\FloatBarrier
\section*{Data availability}
The data used to generate the figures and tables can be obtained from the corresponding author upon reasonable
request.

\bibliographystyle{naturemagdoi}
\begingroup
\small
\bibliography{refs}
\endgroup

\section*{Author contributions}
Conceptualization: M.F.P and H.Z.;Investigation: A.A.A.; Formal analysis: M.F.P and A.A.A; Software and code: A.A.A.; Validation: A.A.A.; Project administration: M.F.P; Visualization: A.A.A.; All authors contributed to the Methodology, Writing – original draft, review and editing.

\section*{Additional information}
The authors declare no conflict of interest.
\end{document}